\documentclass[journal]{IEEEtran}

\ifCLASSINFOpdf

\else

\fi

\usepackage{amsmath, amsfonts, amssymb}
\allowdisplaybreaks

\usepackage{algorithmic}
\usepackage{algorithm}
\usepackage{graphicx}
\usepackage{xcolor}
\usepackage{booktabs}
\usepackage{float}
\usepackage{placeins}
\usepackage{cite}
\usepackage{silence}

\usepackage{newtxtext}

\usepackage{xcolor}
\definecolor{revisionblue}{RGB}{0,0,200}

\newif\ifrevision
\revisionfalse    

\newenvironment{revtext}{}{}
\newenvironment{reviewfocus}{%
  \ifrevision\color{revisionblue}\fi%
}{}

\begin{document}

\title{Energy-Penalized Fair Sensing and Distributed \\ Computing in UAV-Assisted Space-Air-Ground \\ ISCC Networks}


\author{Haoran~Hong,
        Kunlun~Wang,
        Qingqing~Wu,
        and~Yao~Ge%
\thanks{H. Hong and K. Wang are with the Shanghai Key Laboratory of Multidimensional Information Processing, East China Normal University, Shanghai 200241, China, and also with the School of Information and Electronic Engineering, East China Normal University, Shanghai 200241, China (e-mail: 51285904031@stu.ecnu.edu.cn; klwang@cee.ecnu.edu.cn).}%
\thanks{Q. Wu is with the Department of Electronic Engineering, Shanghai Jiao Tong University, Shanghai 200240, China (e-mail: qingqingwu@sjtu.edu.cn).}%
\thanks{Y. Ge is with the AUMOVIO--NTU Corporate Lab, Nanyang Technological University, Singapore (e-mail: yao.ge@ntu.edu.sg).}%
}

\maketitle

\begin{abstract}
\begin{revtext}
\begin{reviewfocus}
Autonomous wireless missions in infrastructure-limited areas require an aerial platform not only to communicate with ground terminals and sense their physical surroundings, but also to convert the acquired observations into processed information before the mission ends. This paper investigates such an integrated sensing, communication, and computing (ISCC) service chain in a space--air--ground network assisted by an unmanned aerial vehicle (UAV). The rotary-wing UAV uses dual-functional beams for simultaneous target probing and downlink control, executes part of the resulting workload onboard, and offloads the remainder to low-Earth-orbit edge servers. Unlike conventional mobile edge computing with prescribed task arrivals, the computation demand here is endogenous: the UAV trajectory and dual-functional-beam power determine both the sensing information collected and the amount and timing of workload entering the buffer. We formulate a mission-level model that couples UAV kinematics, radar and communication links, local execution, satellite offloading, and one-slot-delayed information causality. An energy-penalized fair sensing utility then balances worst-target sensing information against propulsion and onboard-computing costs. To solve the resulting non-convex design, we develop an alternating surrogate-based trajectory and resource optimization (ASTRO) algorithm using direction-aware rate bounds, a first-order-consistent computing-energy majorizer, and induced-power lifting. Under the stated regularity conditions, ASTRO preserves feasibility, monotonically improves the exact utility, and converges to a stationary point satisfying the Karush--Kuhn--Tucker conditions. Numerical results show that jointly coordinating communication, sensing, and dual-tier computing produces computation-aware trajectories and favorable sensing--energy tradeoffs under both structured and randomized user geometries.
\end{reviewfocus}
\end{revtext}
\end{abstract}


\IEEEpeerreviewmaketitle

\section{INTRODUCTION}
\begin{revtext}
Sixth-generation (6G) wireless networks are expected to support autonomous services that must communicate, perceive, and react within the same operational loop \cite{wang2023road}. Examples include post-disaster assessment, wildfire and coastline monitoring, autonomous transportation, and inspection of remote energy infrastructure. These applications require reliable control/status connectivity and high-quality knowledge of the surrounding physical state. Integrated sensing and communication (ISAC) addresses the radio-access part of this demand by allowing shared spectrum and radio-frequency (RF) front ends to carry data while probing targets \cite{wei2023integrated,Liu2022ISAC,Zhang2022Enabling}. Yet the value of a radar echo is realized only after it is transformed into detections, labels, coordinates, or alarms. This requirement motivates integrated sensing, communication, and computing (ISCC), which extends ISAC from signal acquisition to an end-to-end information-processing service \cite{Wen2024Survey,He2024Integrated}.

Unmanned aerial vehicles (UAVs) are attractive ISCC platforms because their mobility can establish line-of-sight links, improve sensing geometry, and rapidly restore service where terrestrial infrastructure is unavailable or damaged \cite{mozaffari2019tutorial,Wu2018Joint,mu2023uav,Jing2024ISAC}. In the mission considered here, a rotary-wing UAV uses dual-functional radar--communication beams to sense objects co-located with ground terminals while maintaining their downlink control/status connections. The same platform must then process the sensing-derived workload before departure. Its onboard processor is nevertheless constrained by size, weight, and power, whereas sustained flight already incurs substantial propulsion energy. Low-Earth-orbit (LEO) satellites equipped with edge servers provide a complementary computing tier: the UAV can offload data when a satellite is visible, without relying on a surviving terrestrial backhaul. The resulting space--air--ground architecture therefore connects the three functions physically---ISAC beams acquire and communicate information, space--air links transport the induced workload, and UAV/LEO processors convert it into usable results.

\begin{reviewfocus}
This closed service chain creates a coupling that is absent from conventional UAV mobile edge computing (MEC). In MEC, task arrivals are normally prescribed by ground applications before trajectory and resource decisions are made. Here, the arrival process is itself controlled by the UAV: flying closer to a target or allocating more ISAC power improves the estimation-information rate, but it also generates more workload for subsequent feature extraction or inference. That workload can be executed locally or offloaded only after it has entered the UAV buffer. Consequently, a sensing-favorable trajectory may overload the downstream service process, while an overly conservative sensing policy may leave useful geometry unexploited. The mission planner must therefore decide \emph{where to fly, how strongly to sense and communicate, and where the induced workload should be processed} as mutually dependent choices.
\end{reviewfocus}

LEO access adds a second temporal layer to this dependence. Satellite visibility and channel quality evolve with the ephemeris, so remote service is abundant in some slots and unavailable in others. Local execution is continuously accessible but carries a cubic central-processing-unit (CPU) energy cost; satellite offloading avoids that cost but competes with the ISAC beams for the UAV's instantaneous radio-power budget. Meanwhile, UAV motion simultaneously changes the ground radar and communication links and the propulsion expenditure. These interactions couple mobility, communication, sensing, buffering, and dual-tier computing across slots, producing a non-convex optimization problem with constraint directions that must be handled carefully to retain causal feasibility.

\begin{reviewfocus}
This work asks how these resources should be coordinated when sensing is not merely served by the network but also creates the computation demand that the network must serve. At the mission-planning time scale, we map the estimation information acquired from each target to workload-equivalent data, impose a one-slot-delayed sensing--then--computing causality law, and require a prescribed portion of that workload to be completed. The novelty of our formulation lies in its decision-dependent sensing--computing queue: the UAV trajectory and ISAC power jointly shape the endogenous workload-arrival process, while the ephemeris-dependent LEO links and the onboard processor jointly determine how the resulting workload is served. Unlike conventional formulations with exogenous task arrivals, this coupling integrates sensing generation, UAV mobility, and distributed computation within a unified causal optimization framework.
\end{reviewfocus}

\subsection{Related Works}
UAV-assisted MEC has established the benefit of jointly optimizing communication, computation, and mobility \cite{du2019joint,liu2022resource,han2023joint}. The UAV may act as a mobile server or relay: its trajectory reshapes access channels, while task partitioning balances local execution and offloading. Learning-based methods, including soft actor--critic (SAC), have also been introduced for continuous trajectory/resource control when repeated optimization is costly \cite{zhou2022sactr}. These studies provide important communication--computing design tools, but the tasks are produced by external applications. Once an arrival trace or distribution is fixed, changing the UAV sensing action does not change how much future work enters the system.

UAV-ISAC research jointly designs mobility, waveform resources, and sensing/communication quality \cite{Jing2024ISAC,Liu2023Sensing,hu2022trajectory,lyu2023joint,Liu2024UAV}. It shows that aerial motion can improve target illumination and data links while trading sensing quality against flight energy. Most such formulations, however, terminate the service chain at a communication or estimation metric. Recent UAV-ISCC work incorporates computation for federated learning, inference, or task processing \cite{qi2022integrating,huang2023unmanned,zhou2024uaviscac,Tang2025Integrated,qin2025urllc}; queue-aware and constrained SAC designs further demonstrate the relevance of learning-based continuous control \cite{qin2025urllc,li2025csac,chen2026lstm_sac}. The processing tier in these models is mainly terrestrial or onboard, and the sensing-dependent arrival process is not causally served through a time-varying satellite tier.

\begin{reviewfocus}
Space--air--ground computing uses wide-area satellite coverage and edge resources to extend communication and computing beyond terrestrial infrastructure \cite{10879508,10579794}. Existing space--air--ground mobile edge computing (SAG-MEC) studies commonly optimize association, routing, or computation allocation for exogenous user tasks. In contrast, coupling UAV-ISCC with LEO computing produces a two-sided dependence: a trajectory/power update changes both the sensing reward and the future workload placed on the UAV and satellites, while LEO visibility determines when that workload can be removed. The contribution of this paper is a unified modeling and optimization framework for the endogenous sensing--communication--computing flow, in which UAV mobility and ISAC power jointly determine workload generation, while onboard processing and ephemeris-dependent LEO offloading govern its causal service. To address the resulting decision-dependent coupling, we develop the alternating surrogate-based trajectory and resource optimization (ASTRO) framework, which integrates direction-aware rate approximations, a first-order-consistent computing-energy majorizer, and induced-power lifting into a feasibility-preserving alternating procedure with a stationary-point convergence guarantee.
\end{reviewfocus}

\subsection{Main Contributions}
The main contributions are summarized as follows:
\begin{itemize}
    \item We develop a mission-level space--air--ground ISCC (SAG-ISCC) model that explicitly links all three functions: dual-functional beams maintain communication quality of service (QoS) and acquire sensing information; the UAV trajectory and ISAC power generate endogenous workload arrivals; and onboard computing together with ephemeris-dependent LEO offloading causally serves the resulting buffer. An energy-penalized fair sensing utility (EPFSU) protects the worst-sensed target while giving the sensing--energy tradeoff a Pareto interpretation.
    \item We propose the ASTRO algorithm for the coupled design. Direction-aware sensing/offloading bounds, a first-order-consistent CPU-energy majorizer, and induced-power lifting form inner convex subproblems. Under the stated regularity conditions, ASTRO is recursively feasible, monotonically improves the exact EPFSU, and converges to a Karush--Kuhn--Tucker (KKT) stationary point.
    \item We compare ASTRO with mechanism-isolating ablations and a SAC-based joint trajectory/resource baseline.The experiments connect the observed trajectories and scheduling decisions to communication, sensing, and computing bottlenecks, and evaluate the sensing--energy tradeoff and mission-specific solution cost under structured and randomized user geometries.
\end{itemize}
\end{revtext}

Sections~II--VI present the system model, problem formulation, ASTRO, numerical results, and conclusion, respectively.

\textit{Notation:} Boldface lowercase letters denote vectors, calligraphic uppercase letters denote index sets, $(\cdot)^T$ denotes transpose, $\|\cdot\|$ denotes the Euclidean norm, and $\mathbb{R}^n$ denotes the $n$-dimensional real space.

\section{System Model}

\subsection{System Architecture and UAV Flight Model}
\begin{figure}[t]
    \centering
    \includegraphics[width=\linewidth]{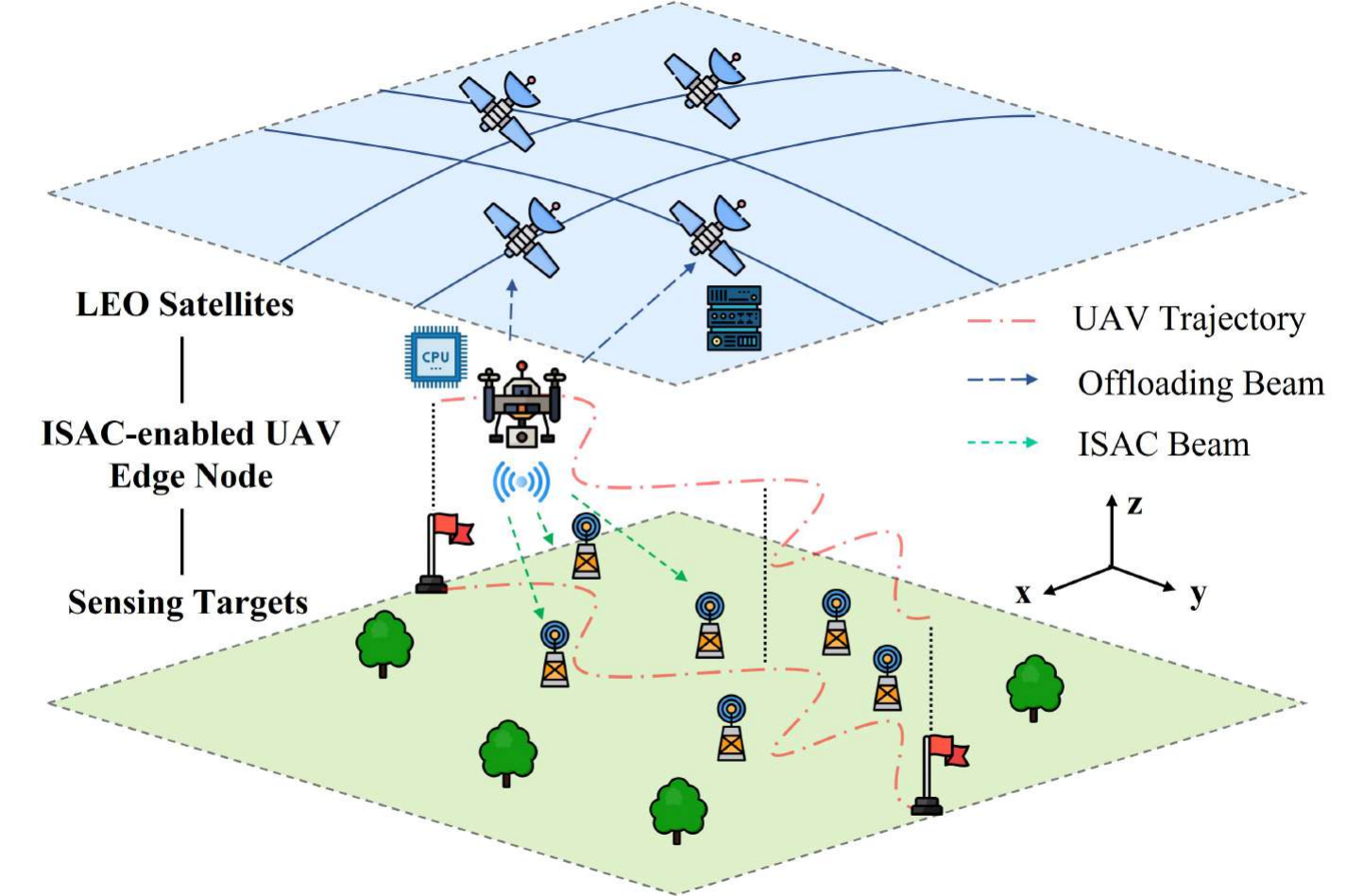}
    \caption{System model of the UAV-assisted SAG-ISCC architecture.}
    \label{fig_system_model}
\end{figure}

\begin{revtext}
As shown in Fig.~\ref{fig_system_model}, one rotary-wing UAV serves $K$ ground users (GUs) while offloading workload to $M$ LEO satellites with satellite edge-computing (SEC) servers. A GU denotes a terminal co-located with an object whose state is sensed by radar while control/status data are delivered by communication. Let $\mathcal K=\{1,\ldots,K\}$ and $\mathcal M=\{1,\ldots,M\}$.

The UAV performs four coupled operations during the mission. It illuminates the GUs with orthogonal dual-functional beams, maintains a minimum downlink rate on each beam, converts the acquired sensing information into processing workload, and divides the causally available workload between local execution and visible SEC satellites. The processed outputs are assumed to be compact semantic products, such as detection labels or target coordinates. The model consequently focuses on the forward sensing--computation flow; the much smaller result-return traffic is discussed in Section~II-C.

\begin{reviewfocus}
Co-location is a geometric interface rather than an assumption that communication data and sensing information are identical. It represents, for example, an infrastructure asset whose command/status link remains active while its physical state is sensed. The downlink and radar rates therefore quantify connectivity and target-state acquisition, respectively. Separate terminal and target coordinates can be introduced without changing the buffer coupling or ASTRO blocks; the trajectory would then balance the two geometries.
\end{reviewfocus}

The mission time $T$ is divided into $Z$ slots of duration $\delta_t=T/Z$, indexed by $\mathcal Z=\{1,\ldots,Z\}$. At fixed altitude $H_{\rm uav}$, the UAV horizontal waypoint is $\mathbf q[z]=(x[z],y[z])^T$ and GU $k$ is at $\mathbf u_k=(x_k,y_k)^T$. Define the motion-index sets $\mathcal Z_v=\{1,\ldots,Z-1\}$ and $\mathcal Z_a=\{2,\ldots,Z-1\}$. Satellite positions $\mathbf q_m^{\rm sat}[z]$ and visibility are obtained from their ephemerides; channels are quasi-static within each slot.

We assume that GU locations, large-scale terrestrial channel parameters, and satellite ephemerides are available to the offline mission planner. This is appropriate for scheduled inspection or emergency-response sorties in which an initial map is provided by reconnaissance or network registration. Small-scale fading and fast beam tracking occur on a shorter time scale and are not optimized here. The slot duration is selected so that the UAV displacement is small relative to the link distances, making the position and large-scale channels effectively constant within a slot.

\end{revtext}

The trajectory-dependent speed and acceleration satisfy
\begin{equation}
\begin{split}
v[z] &= \frac{\Vert \mathbf{q}[z+1] - \mathbf{q}[z] \Vert}{\delta_t} \le V_{\max},\quad z\in\mathcal Z_v, \\
a[z] &= \frac{\Vert\mathbf q[z+1]-2\mathbf q[z]+\mathbf q[z-1]\Vert}{\delta_t^2}
\le a_{\max},\quad z\in\mathcal Z_a.
\end{split}
\end{equation}
For the slotwise propulsion-energy quadrature, the terminal speed is held at $v[Z]=v[Z-1]$.
Using the standard rotary-wing model in \cite{Zeng2017Energy}, the instantaneous propulsion power is
\begin{equation}\label{eq:P_fly}
\begin{split}
P_{\text{fly}}[z] = & \underbrace{P_0 \left(1 + \frac{3 v[z]^2}{U_{\text{tip}}^2}\right)}_{\text{Blade profile}} \\
& + \underbrace{P_i \sqrt{\sqrt{1 + \frac{v[z]^4}{4v_0^4}} - \frac{v[z]^2}{2v_0^2}}}_{\text{Induced}} + \underbrace{\frac{1}{2} d_0 \rho_{\rm air} s A v[z]^3}_{\text{Parasite}},
\end{split}
\end{equation}
where $P_0$ and $P_i$ are the blade-profile and induced powers in hovering, $U_{\rm tip}$ is the rotor-tip speed, $v_0$ is the mean induced velocity in hovering, $d_0$ is the fuselage drag ratio, $\rho_{\rm air}$ is the air density, $s$ is the rotor solidity, and $A$ is the rotor-disc area \cite{Zeng2017Energy}. The endpoint constraints and total propulsion energy are
\begin{equation}\label{eq:traj_bound}
\mathbf{q}[1] = \mathbf{q}_{\text{start}}, \quad \mathbf{q}[Z] = \mathbf{q}_{\text{end}}.
\end{equation}
\begin{equation}\label{eq:E_fly_total}
E_{\text{fly}} = \sum_{z=1}^Z P_{\text{fly}}[z] \delta_t.
\end{equation}

\subsection{ISAC-Based Endogenous Data Generation Model}
\begin{revtext}
\begin{reviewfocus}
At the physical layer, a stabilized uniform planar array applies conventional directional steering toward each scheduled line-of-sight (LoS) link. Its deterministic main-lobe gain is absorbed into the reference gains below, so fast-time beamforming coefficients do not appear as mission-level decision variables. The ISAC signal on each orthogonal sub-band carries control/status information to a GU while the reflected component supports target estimation. With compensated Doppler and a Swerling-0 target of radar cross-section $\sigma$ \cite{Jing2024ISAC,lyu2023joint}, the two-way radar gain is \cite{Skolnik2008Radar}
\begin{equation}
h_k^{\text{rad}}[z] = \frac{\beta_0}{(d_k[z])^4} = \frac{\beta_0}{\left(\Vert\mathbf{q}[z]-\mathbf{u}_k\Vert^2+H_{\text{uav}}^2\right)^2},
\end{equation}
where $\beta_0=G_tG_r\lambda_{\rm rad}^2\sigma/(4\pi)^3$, $G_t$ and $G_r$ are the transmit and receive antenna gains, $\lambda_{\rm rad}$ is the radar wavelength, and $\sigma$ is the radar cross section.

Non-overlapping orthogonal frequency-division multiple-access (OFDMA) sub-bands suppress inter-beam interference \cite{11020763}; hence $B_{\rm sub}=B_{\rm total}/K$. With dual-functional radar--communication signals \cite{11391499}, the sensing signal-to-noise ratio (SNR) is
\begin{equation}\label{eq:sensing_snr}
\gamma_k[z] = \frac{p_k^{\text{isac}}[z]h_k^{\text{rad}}[z]}{\sigma_{\text{uav}}^2},
\end{equation}
where $p_k^{\rm isac}[z]$ is the beam power and $\sigma_{\rm uav}^2$ is receiver noise. The radar estimation-information rate is \cite{10129042}
\begin{equation}
R_k^{\text{rad}}[z]=B_{\text{sub}}\log_{2}(1+\gamma_k[z]).
\end{equation}
\end{reviewfocus}

The corresponding LoS communication gain is
\begin{equation}\label{eq:comm_channel}
h_k^{\text{com}}[z] = \frac{\beta_{\text{com}}}{\Vert\mathbf{q}[z]-\mathbf{u}_k\Vert^2+H_{\text{uav}}^2},
\end{equation}
where $\beta_{\rm com}$ is the reference gain, and the rate is
\begin{equation}
R_k^{\text{com}}[z]=B_{\text{sub}}\log_{2}\left(1+\frac{p_k^{\text{isac}}[z]h_k^{\text{com}}[z]}{\sigma_{\text{com}}^{2}}\right).
\end{equation}

\begin{reviewfocus}
$R_k^{\rm rad}[z]$ is an information-centric estimation rate, not an analog-to-digital-converter (ADC) sampling rate \cite{zhou2024uaviscac,huang2023unmanned}. After fixed front-end processing, the calibrated coefficient $\mu>0$ maps one sensing-information bit to workload-equivalent task bits. The separate density $\phi$ maps workload bits to CPU cycles. Thus,
\begin{equation}\label{eq:data_in}
D_{\text{in}}[z]=\sum_{k=1}^K \mu R_k^{\text{rad}}[z] \delta_t.
\end{equation}
The pair $(\mu,\phi)$ therefore calibrates a particular sensing/processing pipeline without exposing waveform-sampling and inference internals to the mission-level optimizer. This abstraction is useful, for example, when a higher-quality sensing frame activates more feature extraction, association, or inference operations. Crucially, $D_{\rm in}[z]$ is not known independently of the decision variables: it increases with the ISAC power and changes with the UAV--target range. This endogenous arrival mechanism is what distinguishes the model from an MEC queue fed by a prescribed task trace.

Operationally, $(\mu,\phi)$ are fixed before mission optimization rather than adapted to improve the objective. For a given front end and inference stack, $\mu$ can be calibrated from the representation volume produced at several sensing-information levels, while $\phi$ follows cycle-level profiling of the downstream task. A change in sampling, quantization, antenna processing, or neural architecture therefore requires recalibration, but does not change the sensing--arrival--service chronology. This separation prevents the optimizer from altering the workload units artificially. If an implementation retains raw radar frames instead of semantic tasks, $D_{\rm in}[z]$ can be replaced by a measured differentiable generation law, or by conservative piecewise-affine bounds, without changing the cumulative causality construction.
\end{reviewfocus}

\end{revtext}

\subsection{Satellite Offloading and Dual-Tier Computation Model}
The generated workload is divisible across independent sensing frames or feature batches. Once available in the UAV buffer, a batch can be processed locally or transmitted to one of the visible SEC satellites; it is not processed twice. Let $l_{\rm loc}[z]$ be the locally processed volume. With computation density $\phi$, $f_{\rm cpu}[z]=l_{\rm loc}[z]\phi/\delta_t$ and the complementary metal--oxide--semiconductor (CMOS) energy is \cite{Ji2021Energy,You2017Energy}
\begin{equation}
E_{\text{comp}}^{\text{loc}}[z]=\kappa_{\text{uav}} \left(\frac{l_{\text{loc}}[z]\phi}{\delta_t}\right)^3 \delta_t,
\end{equation}
where $\kappa_{\rm uav}$ is the effective capacitance coefficient and $l_{\rm loc}[z]\le f_{\rm cpu}^{\max}\delta_t/\phi$. The mission computing energy is
\begin{equation}\label{eq:E_comp_total}
E_{\text{comp}} = \sum_{z=1}^Z E_{\text{comp}}^{\text{loc}}[z].
\end{equation}
\begin{revtext}
\begin{reviewfocus}
We price propulsion and local computing because they are the platform costs directly coupled to trajectory and task allocation; RF expenditure is regulated by the instantaneous power budget in \eqref{eq:P0_pwr}. This separation lets the utility express endurance-related costs without counting the same RF decision in both a price and a hard limit. If required by another platform, a linear RF-energy term can be appended without changing ASTRO's convexity structure.
\end{reviewfocus}

For LEO offloading, $\alpha_m[z]\in\{0,1\}$ indicates whether satellite $m$ exceeds the minimum elevation angle. Including aggregate atmospheric attenuation $\xi_{\rm atm}$ \cite{Panagopoulos2004Satellite}, its free-space gain is \cite{Xu2023Space}
\begin{equation}
h_m^{\text{sat}}[z] = \xi_{\text{atm}}\frac{G_{\text{tx},m}[z]G_{\text{rx}}\lambda_{\text{sat}}^2}{(4\pi d_m^{\text{sat}}[z])^2},
\end{equation}
where $G_{{\rm tx},m}[z]$ includes ephemeris-based scan loss, $G_{\rm rx}$ is the satellite receive gain, $\lambda_{\rm sat}$ is the link wavelength, and $d_m^{\rm sat}[z]$ is the slant distance \cite{Xiao2022Antenna}. \begin{reviewfocus}Because the mission area is negligible relative to the LEO range, $d_m^{\rm sat}[z]$ is evaluated at its center $\mathbf q_c$, with relative error bounded by the area-radius-to-slant-range ratio. Thus, $\alpha_m[z]$ and $h_m^{\rm sat}[z]$ are deterministic time-varying parameters; task arrivals, the shared RF budget, and flow constraints retain the optimization coupling.\end{reviewfocus}

By adopting OFDMA to avoid co-channel interference during multi-satellite offloading, the task offloading rate to satellite $m$ is
\begin{equation}\label{eq:off_rate}
R_m^{\text{off}}[z] = \alpha_m[z]B_{\text{sat}}\log_2\left(1+\frac{p_m^{\text{off}}[z]h_m^{\text{sat}}[z]}{\sigma_{\text{sat}}^2}\right),
\end{equation}
where $B_{\rm sat}$, $p_m^{\rm off}[z]$, and $\sigma_{\rm sat}^2$ denote offloading bandwidth, power, and noise. The offloaded volume is
\begin{equation}
D_{\text{out}}[z] = \sum_{m=1}^M R_m^{\text{off}}[z]\delta_t.
\end{equation}

Following the standard data-partition model \cite{Xu2023Edge,11320919,7542156}, independent frames or feature batches are abstracted as continuously divisible workload. This relaxation is accurate when a slot aggregates many small processing units. SEC outputs are assumed to be compact semantic results and much smaller than their inputs \cite{10915662}; their return-link cost is therefore omitted. Inter-satellite routing and detailed execution latency within an SEC server are also outside the UAV-side planning state.

Furthermore, the accumulated data offloaded to satellite $m$ must not violate its maximum SEC processing capacity over the mission:
\begin{equation}
\sum_{z=1}^Z R_m^{\text{off}}[z]\delta_t \cdot \phi \leq T \cdot F_m^{\text{sat}},
\end{equation}
where $F_m^{\rm sat}$ is the CPU frequency reserved for the mission; the two sides are the required and available cycles. \begin{reviewfocus}The model therefore controls admission to the satellite tier rather than its internal scheduling, while $\alpha_m[z]$ explicitly represents visibility transitions.

The aggregate constraint has a service-reservation interpretation: every bit admitted through $R_m^{\rm off}[z]$ is backed by sufficient SEC cycles over the mission horizon. The present planning model assumes that internal satellite scheduling and return of the compact result are completed within this reserved service contract, so neither is optimized with the UAV trajectory. For applications with a strict processing deadline, a satellite queue and completed-service variable can be introduced as
\begin{equation*}
\begin{aligned}
Q_m^{\rm sat}[z+1]
&=Q_m^{\rm sat}[z]+R_m^{\rm off}[z]\delta_t-l_m^{\rm sat}[z],\\
0\le l_m^{\rm sat}[z]
&\le \frac{F_m^{\rm sat}\delta_t}{\phi}.
\end{aligned}
\end{equation*}
The completion constraint would then count $l_m^{\rm sat}[z]$ rather than data merely transmitted to the satellite. These additional linear queue relations enlarge the resource block but preserve the central endogenous-arrival and cross-tier coupling. Accordingly, our claims concern UAV-side mission planning with reserved SEC service, not packet-level routing, handover, or satellite processor scheduling.
\end{reviewfocus}
\end{revtext}

\subsection{Dynamic Task Flow and Information Causality}
\begin{revtext}
\begin{reviewfocus}

The preceding models are coupled through a logical buffer at the UAV. During slot $z$, the current ISAC decision produces $D_{\rm in}[z]$; because front-end processing and task packaging require nonzero time, that newly generated workload becomes serviceable from slot $z+1$. The local processor and satellite links may nevertheless serve older buffered data during slot $z$. With this one-slot delay, cumulative service cannot exceed the workload generated through the preceding slot:
\begin{equation}\label{eq:causality_def}
\sum_{i=1}^z \left( D_{\text{out}}[i] + l_{\text{loc}}[i] \right) \leq \sum_{i=1}^{z-1} D_{\text{in}}[i], \quad \forall z \in \mathcal{Z},
\end{equation}
where $\sum_{i=1}^0D_{\rm in}[i]\triangleq0$. Equivalently, the post-service backlog is
\begin{equation}\label{eq:buffer_state}
Q_{\mathrm{buf}}[z]
=\sum_{i=1}^{z-1}D_{\mathrm{in}}[i]
-\sum_{i=1}^{z}\big(D_{\mathrm{out}}[i]+l_{\mathrm{loc}}[i]\big)\ge0,
\end{equation}
which will be visualized in Section~V.

A required fraction $\rho\in(0,1]$ of the generated workload must be completed:
\begin{equation}\label{eq:task_completion}
\sum_{z=1}^Z \left( D_{\text{out}}[z] + l_{\text{loc}}[z] \right) \geq \rho \sum_{z=1}^Z D_{\text{in}}[z].
\end{equation}
The parameter $\rho$ specifies the sensed-workload fraction processed before departure. Equation~\eqref{eq:causality_def} imposes slot-wise causality, whereas Equation~\eqref{eq:task_completion} enforces end-of-mission completion without bounding peak occupancy. A storage-constrained implementation can add $Q_{\rm buf}[z]\le Q_{\max}$ without changing the endogenous-flow interpretation.

Unlike exogenous MEC arrivals, $D_{\rm in}[z]$ depends on sensing power and trajectory. In particular,
\begin{equation}\label{eq:endogenous_derivative}
\frac{\partial D_{\rm in}[z]}{\partial p_k^{\rm isac}[z]}
=
\frac{\mu B_{\rm sub}\delta_t}{\ln2}
\frac{h_k^{\rm rad}[z]}
{\sigma_{\rm uav}^2+p_k^{\rm isac}[z]h_k^{\rm rad}[z]}
>0,
\end{equation}
and $\nabla_{\mathbf q[z]}D_{\rm in}[z]\neq\mathbf0$ except at isolated stationary points. Thus, power or trajectory changes both sensing utility and future causal arrivals---the endogenous coupling exploited by ASTRO.
\end{reviewfocus}
\end{revtext}

\section{Problem Formulation and Analysis}
\begin{revtext}

\begin{reviewfocus}
Our design objective is to maximize the sensing information collected from the worst-served target while explicitly pricing the two energy costs that dominate the proposed mission-level optimization. We define the \emph{Energy-Penalized Fair Sensing Utility} (EPFSU)
\begin{equation}\label{eq:epfsu}
U_{\text{sys}} = \min_{k \in \mathcal{K}} \left\{ \sum_{z=1}^Z \mu R_k^{\text{rad}}[z]\delta_t \right\} - \eta_1 E_{\text{fly}} - \eta_2 E_{\text{comp}},
\end{equation}
where $\eta_1,\eta_2\ge0$ are operator-selected energy prices (bits/J), fixed before optimization to express the mission designer's sensing--endurance preference. They are design parameters rather than solution-dependent Lagrange multipliers.

\textbf{Proposition 1 (Pareto property):} For $\eta_1,\eta_2>0$, every global maximizer of \eqref{eq:epfsu} is Pareto-efficient in $(Q_{\rm fair},-E_{\rm fly},-E_{\rm comp})$. Indeed, a feasible point dominating a maximizer would strictly increase the positive weighted utility, which is a contradiction. Thus, EPFSU selects a point on the sensing--energy Pareto boundary shaped by endogenous arrivals and dual-tier causality.
\end{reviewfocus}

Recalling the controllable degrees of freedom identified in the system model, let $\Psi \triangleq \left\{ \mathbf{q}[z], p_k^{\text{isac}}[z], p_m^{\text{off}}[z], l_{\text{loc}}[z] \right\}$ denote the set of continuous optimization variables. The joint optimization problem is formulated as:
\begin{subequations}\label{eq:P0}
\begin{align}
\text{(P0)}: \max_{\Psi} \quad & U_{\text{sys}}, \label{eq:P0_obj} \\
\text{s.t.} \quad 
& \mathbf{q}[1] = \mathbf{q}_{\text{start}}, \quad \mathbf{q}[Z] = \mathbf{q}_{\text{end}}, \label{eq:P0_traj1} \\
& \Vert\mathbf{q}[z+1]-\mathbf{q}[z]\Vert \leq V_{\max}\delta_t, \quad \forall z\in\mathcal Z_v, \label{eq:P0_traj2} \\
& \Vert\mathbf{q}[z+1]-2\mathbf{q}[z]+\mathbf{q}[z-1]\Vert \notag \\
& \quad \leq a_{\max}\delta_{t}^{2}, \quad \forall z\in\mathcal Z_a, \label{eq:const_acc} \\
& \sum_{k=1}^K p_k^{\text{isac}}[z] + \sum_{m=1}^M p_m^{\text{off}}[z] \leq P_{\max}, \quad \forall z, \label{eq:P0_pwr} \\
& l_{\text{loc}}[z] \leq \frac{f_{\rm cpu}^{\max} \delta_t}{\phi}, \quad \forall z, \label{eq:P0_cpu1} \\
& \sum_{z=1}^Z R_m^{\text{off}}[z]\delta_t \cdot \phi \leq T \cdot F_m^{\text{sat}}, \quad \forall m, \label{eq:P0_cpu2} \\
& \sum_{i=1}^z \left( D_{\text{out}}[i] + l_{\text{loc}}[i] \right) \leq \sum_{i=1}^{z-1} D_{\text{in}}[i], \quad \forall z, \label{eq:P0_causal} \\
& \sum_{z=1}^Z \left( D_{\text{out}}[z] + l_{\text{loc}}[z] \right) \geq \rho \sum_{z=1}^Z D_{\text{in}}[z], \label{eq:P0_comp} \\
& R_k^{\text{com}}[z] \geq R_{\min}, \quad \forall k, z, \label{eq:P0_qos} \\
& p_k^{\text{isac}}[z], p_m^{\text{off}}[z], l_{\text{loc}}[z] \geq 0, \quad \forall k, m, z. \label{eq:P0_pos}
\end{align}
\end{subequations}

Constraints \eqref{eq:P0_traj1}--\eqref{eq:const_acc} enforce endpoints and UAV kinematics; \eqref{eq:P0_pwr} shares the instantaneous RF budget between ISAC and offloading; \eqref{eq:P0_cpu1}--\eqref{eq:P0_cpu2} impose local/SEC capacities; and \eqref{eq:P0_causal}--\eqref{eq:P0_comp} enforce causal service and mission completion. Equations~\eqref{eq:P0_qos}--\eqref{eq:P0_pos} impose terrestrial QoS and nonnegativity. RF power is therefore physically bounded even though EPFSU prices only propulsion and onboard computing.

Introducing $Q_{\rm fair}$ removes the nonsmooth minimum without relaxation:
\begin{subequations}\label{eq:P0_eq}
\begin{align}
\text{(P0-Eq)}: \max_{\Psi, Q_{\text{fair}}} \quad & Q_{\text{fair}} - \eta_1 E_{\text{fly}} - \eta_2 E_{\text{comp}}, \label{eq:P0_eq_obj} \\
\text{s.t.} \quad 
& \sum_{z=1}^Z \mu R_k^{\text{rad}}[z]\delta_t \geq Q_{\text{fair}}, \quad \forall k \in \mathcal{K}, \label{eq:P0_eq_fair} \\
& Q_{\text{fair}} \geq 0, \label{eq:P0_eq_pos} \\
& \eqref{eq:P0_traj1}\text{--}\eqref{eq:P0_pos}. \nonumber
\end{align}
\end{subequations}
Problem (P0-Eq) remains non-convex: power and trajectory are coupled in the rates, distance-dependent rates are non-concave in $\mathbf q[z]$, concave rates occur on both sides of the cumulative flow inequalities, and rotary-wing propulsion contains induced and cubic-speed terms. Direct global optimization is therefore impractical \cite{boyd2009convex}; Section~IV constructs alternating inner approximations whose directions preserve the original constraints.
\end{revtext}

\section{Joint Trajectory and Resource Allocation Algorithm}
\begin{revtext}

\begin{reviewfocus}
As analyzed in Section III, problem (P0-Eq) is non-convex because the trajectory, sensing/offloading powers, endogenous task arrivals, and aerodynamic energy are coupled. We develop an alternating successive convex approximation (SCA) algorithm, termed as \textbf{ASTRO}, that updates the resource-allocation variables and the UAV trajectory in two blocks. The key design principle is to use \emph{inner} convex approximations for all non-convex constraints: at the current iteration, each surrogate is value-consistent and first-order consistent with the original function, while its feasible set is contained in the original feasible set. This construction is essential for preserving task causality and for establishing the convergence result given later. Let $r$ denote the outer iteration index.
\end{reviewfocus}

\subsection{Resource Allocation Optimization Subproblem}
For a given trajectory $\mathbf{q}^{(r)}[z]$, all terrestrial and satellite channel coefficients are fixed. The resource block optimizes $\Psi_{\mathrm{res}}=\{p_k^{\mathrm{isac}}[z],p_m^{\mathrm{off}}[z],l_{\mathrm{loc}}[z],Q_{\mathrm{fair}}\}$. With fixed channels, $R_k^{\mathrm{rad}}[z]$, $R_k^{\mathrm{com}}[z]$, and $R_m^{\mathrm{off}}[z]$ are concave functions of their corresponding transmit powers. The non-convexity of this block is caused by placing these concave rate functions on the wrong side of the satellite-capacity, causality, and task-completion inequalities.

\begin{reviewfocus}
For a differentiable concave rate, the tangent in power is a global affine upper bound. Let $\Delta p_m^{\rm off}[z]=p_m^{\rm off}[z]-p_m^{\rm off,(r)}[z]$ and $\Delta p_k^{\rm isac}[z]=p_k^{\rm isac}[z]-p_k^{\rm isac,(r)}[z]$. Then,
\begin{subequations}
\begin{align}
\widetilde R_m^{\rm off,(r)}[z]
&=R_m^{\rm off,(r)}[z]+\nabla_pR_m^{\rm off,(r)}[z]\Delta p_m^{\rm off}[z],\label{eq:taylor_R_off}\\
\widetilde R_k^{\rm rad,(r)}[z]
&=R_k^{\rm rad,(r)}[z]+\nabla_pR_k^{\rm rad,(r)}[z]\Delta p_k^{\rm isac}[z].\label{eq:taylor_R_rad_power}
\end{align}
\end{subequations}
Accordingly, define $\widetilde D_{\mathrm{out}}^{(r)}[z]=\sum_m\widetilde R_m^{\mathrm{off},(r)}[z]\delta_t$ and $\widetilde D_{\mathrm{in}}^{(r)}[z]=\sum_k\mu\widetilde R_k^{\mathrm{rad},(r)}[z]\delta_t$. Because $\widetilde D_{\mathrm{out}}^{(r)}[z]\ge D_{\mathrm{out}}[z]$, replacing the left-hand side of the causality constraint by $\widetilde D_{\mathrm{out}}^{(r)}[z]$ makes the constraint more restrictive; thus, every feasible point of the surrogate satisfies the original causality constraint. Likewise, since $\widetilde D_{\mathrm{in}}^{(r)}[z]\ge D_{\mathrm{in}}[z]$, using it on the right-hand side of the task-completion constraint is conservative. Both upper bounds are tight and gradient-matched at the current power allocation.

The local-computing energy requires particular care in the convergence proof. Let
\begin{equation}\label{eq:cpu_coeff}
c_{\rm cpu}\triangleq \frac{\kappa_{\rm uav}\phi^3}{\delta_t^2},\qquad
l_{\max}\triangleq \frac{f_{\rm cpu}^{\max}\delta_t}{\phi},
\end{equation}
so that $E_{\rm comp}^{\rm loc}[z]=c_{\rm cpu}l_{\rm loc}[z]^3$ on $0\le l_{\rm loc}[z]\le l_{\max}$. At the current iterate $l_{\rm loc}^{(r)}[z]$, define the quadratic majorizer
\begin{equation}\label{eq:cpu_majorizer}
\begin{split}
\widehat E_{\rm comp}^{(r)}[z]
=c_{\rm cpu}\Big[&(l_{\rm loc}^{(r)}[z])^3
+3(l_{\rm loc}^{(r)}[z])^2\Delta l_z\\
&+(l_{\max}+2l_{\rm loc}^{(r)}[z])(\Delta l_z)^2\Big],
\end{split}
\end{equation}
where $\Delta l_z=l_{\rm loc}[z]-l_{\rm loc}^{(r)}[z]$. Equation~\eqref{eq:cpu_majorizer} is a first-order-consistent global upper bound. Indeed, its approximation error admits the exact factorization
\begin{equation}\label{eq:cpu_majorizer_error}
\begin{split}
\widehat E_{\rm comp}^{(r)}[z]-E_{\rm comp}^{\rm loc}[z]
={}&c_{\rm cpu}(l_{\rm loc}[z]-l_{\rm loc}^{(r)}[z])^2\\
&\times(l_{\max}-l_{\rm loc}[z])\ge0.
\end{split}
\end{equation}
Hence, the majorizer is globally valid and value/gradient matched at $l_{\rm loc}^{(r)}[z]$; its negative is a tangent concave surrogate of the utility contribution.
\end{reviewfocus}

The resource-allocation subproblem is therefore
\begin{subequations}\label{eq:sub1}
\begin{align}
\text{(P1)}:\quad \max_{\Psi_{\mathrm{res}}}\quad
&Q_{\mathrm{fair}}-\eta_2\sum_{z=1}^Z\widehat E_{\rm comp}^{(r)}[z],\label{eq:sub1_obj}\\
\text{s.t.}\quad
&\sum_{z=1}^Z\widetilde R_m^{\mathrm{off},(r)}[z]\delta_t\,\phi
\le T F_m^{\mathrm{sat}},\ \forall m,\label{eq:sub1_cpu2}\\
&\sum_{i=1}^z\big(\widetilde D_{\mathrm{out}}^{(r)}[i]+l_{\mathrm{loc}}[i]\big)
\le\sum_{i=1}^{z-1}D_{\mathrm{in}}[i],\ \forall z,\label{eq:sub1_causal}\\
&\sum_{z=1}^Z\big(D_{\mathrm{out}}[z]+l_{\mathrm{loc}}[z]\big)
\ge \rho\sum_{z=1}^Z\widetilde D_{\mathrm{in}}^{(r)}[z],\label{eq:sub1_comp}\\
&\eqref{eq:P0_pwr},\eqref{eq:P0_cpu1},\eqref{eq:P0_qos},\eqref{eq:P0_pos},
\eqref{eq:P0_eq_fair},\eqref{eq:P0_eq_pos}.\nonumber
\end{align}
\end{subequations}
\begin{reviewfocus}
The objective of (P1) is concave quadratic and its feasible set is convex. Because exact logarithmic terms remain, (P1) is a convex nonlinear program rather than a pure quadratic program and can be solved globally for the current trajectory.
\end{reviewfocus}

\subsection{UAV Trajectory Optimization Subproblem}
Given $\Psi_{\mathrm{res}}^{(r+1)}$ from (P1), the trajectory block updates $\mathbf q[z]$ together with the epigraph variable $Q_{\mathrm{fair}}$. The satellite offloading volumes are fixed in this block because the far-field approximation in Section II-C makes the satellite channel an ephemeris-driven time-varying parameter. The remaining non-convexities arise from the rotary-wing induced-power term and the terrestrial sensing/communication rates.

\begin{reviewfocus}
\textbf{1) Aerodynamic inner approximation:} Let $\Delta\mathbf q[z]\triangleq\mathbf q[z+1]-\mathbf q[z]$ for $z\in\mathcal Z_v$, with $\Delta\mathbf q[Z]=\Delta\mathbf q[Z-1]$ for the terminal quadrature. The blade-profile and parasite terms are convex in $\Delta\mathbf q[z]$; only induced power requires lifting. Introducing $w[z]>0$ gives
\begin{equation}\label{eq:induced_equality}
\frac{1}{w[z]^2}
=w[z]^2+\frac{\|\Delta\mathbf q[z]\|^2}{v_0^2\delta_t^2}.
\end{equation}
We use the inequality form
\begin{equation}\label{eq:induced_nonconvex}
\frac{1}{w[z]^2}
\le w[z]^2+\frac{\|\Delta\mathbf q[z]\|^2}{v_0^2\delta_t^2}.
\end{equation}
For $\eta_1>0$, minimizing the increasing lifted power makes \eqref{eq:induced_nonconvex} tight at the block optimum. Linearizing its convex right-hand side at $(\mathbf q^{(r)},w^{(r)})$ gives
\begin{equation}\label{eq:induced_lower}
\begin{split}
\mathcal G_z^{(r)}(\mathbf q,w)
=&\,2w^{(r)}[z]w[z]-(w^{(r)}[z])^2\\
&+\frac{2(\Delta\mathbf q^{(r)}[z])^T\Delta\mathbf q[z]-\|\Delta\mathbf q^{(r)}[z]\|^2}
{v_0^2\delta_t^2}.
\end{split}
\end{equation}
We therefore impose the conservative convex constraint
\begin{equation}\label{eq:induced_sca}
\frac{1}{w[z]^2}\le \mathcal G_z^{(r)}(\mathbf q,w),\quad \forall z.
\end{equation}
Because $\mathcal G_z^{(r)}$ is a global lower bound, \eqref{eq:induced_sca} is conservative. The lifted flight power is
\begin{equation}\label{eq:P_fly_lifted}
\begin{split}
\widetilde P_{\mathrm{fly}}(\mathbf q[z],w[z])
=&P_0\!\left(1+\frac{3\|\Delta\mathbf q[z]\|^2}{U_{\mathrm{tip}}^2\delta_t^2}\right)+P_iw[z]\\
&+\frac{d_0\rho_{\rm air}sA}{2\delta_t^3}\|\Delta\mathbf q[z]\|^3,
\end{split}
\end{equation}
which is convex in $(\mathbf q,w)$.

\textbf{2) Feasibility-preserving rate bounds:} For target $k$, define
$S_k[z]=\Vert\mathbf q[z]-\mathbf u_k\Vert^2+H_{\mathrm{uav}}^2$ and
\begin{equation}\label{eq:rad_scalar_fun}
\begin{aligned}
g_k^{\mathrm{rad}}(S)&=B_{\mathrm{sub}}\log_2\!\left(1+\frac{A_k^{\mathrm{rad}}[z]}{S^2}\right),\\
A_k^{\mathrm{rad}}[z]&=\frac{\beta_0p_k^{\mathrm{isac},(r+1)}[z]}{\sigma_{\mathrm{uav}}^2}.
\end{aligned}
\end{equation}
For $S>0$, $g_k^{\rm rad}(S)$ is convex and decreasing; hence its tangent is a global lower bound:
\begin{equation}\label{eq:R_rad_lower_q}
\underline R_k^{\mathrm{rad},(r)}[z]
=R_k^{\mathrm{rad},(r)}[z]
+g_k^{\mathrm{rad}\prime}(S_k^{(r)}[z])\big(S_k[z]-S_k^{(r)}[z]\big).
\end{equation}
Since $g_k^{\rm rad\prime}(S)<0$ and $S_k[z]$ is convex in $\mathbf q[z]$, $\underline R_k^{\rm rad,(r)}[z]$ is concave. Define $\underline D_{\rm in}^{(r)}[z]=\sum_k\mu\underline R_k^{\rm rad,(r)}[z]\delta_t$; it is used in fairness and causality, where a lower bound is conservative.

Task completion requires the opposite direction because generated workload appears on its right-hand side. Over the compact kinematic region, the radar-rate gradient is Lipschitz continuous. For any precomputed $L_k^{\rm rad}[z]\ge\sup_{\mathbf q}\|\nabla_{\mathbf q}^2R_k^{\rm rad}(\mathbf q)\|_2$, the descent lemma gives
\begin{equation}\label{eq:R_rad_upper_q}
\begin{split}
\overline R_k^{\mathrm{rad},(r)}[z]
=&R_k^{\mathrm{rad},(r)}[z]
+\big(\nabla_{\mathbf q}R_k^{\mathrm{rad},(r)}[z]\big)^T
\big(\mathbf q[z]-\mathbf q^{(r)}[z]\big)\\
&+\frac{L_k^{\mathrm{rad}}[z]}{2}
\left\|\mathbf q[z]-\mathbf q^{(r)}[z]\right\|^2
\ge R_k^{\mathrm{rad}}[z].
\end{split}
\end{equation}
This convex upper bound matches the exact rate in value and gradient. A conservative $L_k^{\rm rad}[z]$ is obtained by maximizing the analytic Hessian norm over $S_k[z]\ge H_{\rm uav}^2$. Let $\overline D_{\rm in}^{(r)}[z]=\sum_k\mu\overline R_k^{\rm rad,(r)}[z]\delta_t$.

The communication QoS constraint uses the analogous tangent of $g_k^{\rm com}(S)=B_{\rm sub}\log_2(1+A_k^{\rm com}[z]/S)$, where $A_k^{\rm com}[z]=\beta_{\rm com}p_k^{\rm isac,(r+1)}[z]/\sigma_{\rm com}^2$:
\begin{equation}\label{eq:R_com_lower_q}
\underline R_k^{\mathrm{com},(r)}[z]
=R_k^{\mathrm{com},(r)}[z]
+g_k^{\mathrm{com}\prime}(S_k^{(r)}[z])\big(S_k[z]-S_k^{(r)}[z]\big),
\end{equation}
which is concave and no larger than the exact communication rate.

For compactness in the trajectory block, write $\widetilde P_{\mathrm{fly}}[z]\triangleq\widetilde P_{\mathrm{fly}}(\mathbf q[z],w[z])$. Using the above bounds, the trajectory subproblem becomes
\begin{subequations}\label{eq:sub2}
\begin{align}
\text{(P2)}:\quad\max_{\mathbf q,w,Q_{\mathrm{fair}}}\quad
&Q_{\mathrm{fair}}-\eta_1\sum_{z=1}^Z\widetilde P_{\mathrm{fly}}[z]\delta_t,\label{eq:sub2_obj}\\
\text{s.t.}\quad
&\frac{1}{w[z]^2}\le \mathcal G_z^{(r)}(\mathbf q,w),\ \forall z,\label{eq:sub2_induced}\\
&\sum_{z=1}^Z\mu\underline R_k^{\mathrm{rad},(r)}[z]\delta_t\ge Q_{\mathrm{fair}},\ \forall k,\label{eq:sub2_fair}\\
&\sum_{i=1}^z\big(D_{\mathrm{out}}^{(r+1)}[i]+l_{\mathrm{loc}}^{(r+1)}[i]\big)
\le \nonumber\\[-1mm]
&\qquad\sum_{i=1}^{z-1}\underline D_{\mathrm{in}}^{(r)}[i],\ \forall z,\label{eq:sub2_causal}\\
&\rho\sum_{z=1}^Z\overline D_{\mathrm{in}}^{(r)}[z]
\le \nonumber\\[-1mm]
&\qquad\sum_{z=1}^Z\big(D_{\mathrm{out}}^{(r+1)}[z]+l_{\mathrm{loc}}^{(r+1)}[z]\big),\label{eq:sub2_comp}\\
&\underline R_k^{\mathrm{com},(r)}[z]\ge R_{\mathrm{min}},\ \forall k,z,\label{eq:sub2_qos}\\
&w[z]>0,\quad Q_{\mathrm{fair}}\ge0,\ \forall z,\label{eq:sub2_pos}\\
&\eqref{eq:P0_traj1},\eqref{eq:P0_traj2},\nonumber\\[-1mm]
&\eqref{eq:const_acc}.\nonumber
\end{align}
\end{subequations}
Problem (P2) is convex because its objective is concave and every surrogate constraint has the required convex inequality form.
\end{reviewfocus}

\subsection{Algorithm Design, Convergence, and Complexity}
The overall procedure is summarized in Algorithm~\ref{alg:astro}.

\begin{algorithm}[htbp]
\caption{ASTRO Algorithm for EPFSU Maximization}
\label{alg:astro}
\begin{algorithmic}[1]
\renewcommand{\algorithmicrequire}{\textbf{Input:}}
\renewcommand{\algorithmicensure}{\textbf{Output:}}
\REQUIRE System parameters, capacities ($P_{\max}$, $f_{\rm cpu}^{\max}$, $F_m^{\mathrm{sat}}$), tolerance $\epsilon$.
\ENSURE A converged trajectory/resource solution $(\mathbf q^*,\Psi_{\mathrm{res}}^*)$.
\STATE Construct a feasible initial point $(\mathbf q^{(0)},\Psi_{\mathrm{res}}^{(0)})$ for (P0-Eq), e.g., by solving a feasibility problem with a straight-line trajectory and conservative resource allocation.
\STATE Initialize $w^{(0)}[z]$ from the exact induced-power equality \eqref{eq:induced_equality} for the initial trajectory.
\STATE Set $r=0$ and evaluate the lifted objective $\mathcal U_{\mathrm L}^{(0)}$.
\REPEAT
    \STATE \textit{Resource block:} evaluate the channels for $\mathbf q^{(r)}$, construct the affine rate upper bounds \eqref{eq:taylor_R_off}--\eqref{eq:taylor_R_rad_power}, and construct the adaptive CPU-energy majorizer \eqref{eq:cpu_majorizer}.
    \STATE Solve the convex problem (P1) to obtain $\Psi_{\mathrm{res}}^{(r+1)}$.
    \STATE \textit{Trajectory block:} construct the aerodynamic surrogate \eqref{eq:induced_sca}, the sensing lower/upper bounds \eqref{eq:R_rad_lower_q} and \eqref{eq:R_rad_upper_q}, and the communication lower bound.
    \STATE Solve the convex problem (P2) to update $\mathbf q^{(r+1)}$, $w^{(r+1)}$, and $Q_{\mathrm{fair}}^{(r+1)}$.
    \STATE Evaluate the lifted objective $\mathcal U_{\mathrm L}^{(r+1)}$ and set $r\leftarrow r+1$.
\UNTIL{$|\mathcal U_{\mathrm L}^{(r)}-\mathcal U_{\mathrm L}^{(r-1)}|/\max\{1,|\mathcal U_{\mathrm L}^{(r-1)}|\}\le\epsilon$.}
\end{algorithmic}
\end{algorithm}

\begin{reviewfocus}
The resource block first determines how much sensing-generated workload the current geometry can causally support. The trajectory block then reshapes that geometry subject to the resulting processing/offloading schedule and propulsion cost. Their exchange makes the path computation-aware.

The conservative directions can be audited directly from the original inequalities. A lower sensing-rate bound is used when generated data support fairness or appear on the right-hand side of causality, so the surrogate never credits unavailable information. An upper sensing-rate bound is used on the right-hand side of mission completion, so the required workload is never understated. Offloading rates on the left-hand sides of causality and SEC capacity are upper-bounded, while computing and propulsion costs are majorized because their negatives enter a maximization objective. Every bound is tight and gradient-matched at the current iteration. Hence, the current point is feasible for both blocks, and a solution feasible for either inner subproblem remains feasible for the corresponding original constraints. This direction-by-direction construction, rather than block alternation alone, is what supports recursive feasibility and the stationarity statement below.

\textbf{1) Convergence Analysis:} Let $\mathcal U_{\rm L}$ be the exact lifted objective associated with \eqref{eq:induced_nonconvex}. For $\eta_1>0$, the lifted power is increasing in $w[z]$, so \eqref{eq:induced_nonconvex} is tight at a block optimum and the lifted formulation is equivalent to (P0-Eq).

\textbf{Theorem 1 (Recursive feasibility and stationary convergence):}
Assume a feasible initialization, a compact mission region with finite parameters, exact solution of each convex block, and the Mangasarian--Fromovitz constraint qualification together with standard block regularity at every accumulation point. Then, every iterate is feasible for (P0-Eq), the exact EPFSU is monotonically non-decreasing and convergent, and every accumulation point is KKT stationary for (P0-Eq).

\emph{Proof:}
In (P1), the global rate upper bounds and tangent CPU-energy majorizer form an inner feasible approximation and a tangent lower utility, so the update preserves feasibility and ascent. In (P2), the matched lower/upper rate bounds and induced-power inner approximation give the same properties. Compactness yields objective convergence. At an accumulation point, value/gradient consistency makes the block fixed-point conditions coincide with the KKT conditions of the lifted problem \cite{razaviyayn2013unified,scutari2017parallel}; tightness of \eqref{eq:induced_nonconvex} maps the point to (P0-Eq).

The theorem gives the appropriate first-order guarantee for this non-convex problem; it does not assert global optimality. Numerically, the objective stabilizes within eight outer iterations at tolerance $10^{-4}$.
\end{reviewfocus}

\textbf{2) Complexity Analysis:} With approximately $V_1=(K+M+1)Z+1$ and $V_2\approx3Z+1$ variables, a conservative dense interior-point estimate is $\mathcal O(L_{\rm iter}[V_1^{3.5}+V_2^{3.5}]\log(1/\epsilon))$ \cite{nesterov1994interior}, where $L_{\rm iter}$ is the number of outer ASTRO iterations. The precise runtime depends on the conic representation, but the scaling is polynomial and intended for offline mission planning.
\end{revtext}

\flushbottom
\setlength{\textfloatsep}{8pt}
\setlength{\dbltextfloatsep}{8pt}
\setlength{\floatsep}{7pt}
\setlength{\intextsep}{7pt}
\setlength{\parskip}{0pt}
\section{NUMERICAL RESULTS}
\begin{revtext}
\subsection{Simulation Setup and Baseline Schemes}
We consider a 400 m $\times$ 400 m area with $K=6$ GUs and $M=2$ LEO satellites. Table~\ref{tab_params} lists the mission-defining parameters; conventional link and hardware coefficients are stated below to keep the table focused.

\begin{table}[!t]
\caption{Principal Mission and Resource Parameters}
\label{tab_params}
\centering
\footnotesize
\renewcommand{\arraystretch}{0.96}
\begin{tabular}{@{}p{0.61\linewidth}p{0.29\linewidth}@{}}
\toprule
\textbf{Parameter} & \textbf{Value} \\
\midrule
Mission period/slots $T,Z$ & 200 s, 100 \\
UAV/LEO altitudes & 100 m/800 km \\
Maximum RF power $P_{\max}$ & 50 W \\
ISAC/satellite bandwidths & 100/40 MHz \\
Minimum GU rate $R_{\min}$ & 1 Mbit/s \\
Maximum speed/acceleration & 30 m/s, 5 m/s$^2$ \\
UAV/SEC CPU capacities & 1.5/10 GHz \\
Computation density $\phi$ & 1000 cycles/bit \\
Completion ratio $\rho$ & 0.8 \\
Penalty weights $\eta_1,\eta_2$ & 1000, 1000 bits/J \\
\bottomrule
\end{tabular}
\end{table}

\begin{reviewfocus}
The rotary-wing coefficients follow \cite{Zeng2017Energy}. Following the ISAC/radar settings in \cite{Jing2024ISAC,Skolnik2008Radar}, the carrier is 28 GHz, the transmit/receive gains are 20 dB, and the radar cross section is 1 m$^2$. We set $B_{\rm sub}=B_{\rm total}/K$, $\mu=400$, $\beta_{\rm com}=10^{-3}$, and $N_0=-110$ dBm/Hz; receiver noise is $\sigma_x^2=N_0B_x$ after conversion to linear units. The LEO link uses a 2-GHz carrier, 25/36-dB UAV/satellite gains, $\xi_{\rm atm}=1$, and a $30^\circ$ minimum elevation angle, following \cite{Panagopoulos2004Satellite,Xu2023Space}. The CMOS coefficient is $10^{-28}$ \cite{You2017Energy}.

Four controlled ablations are used: straight-line (\textbf{SL}) follows the direct start--destination path; fly--hover--communicate (\textbf{FHC}) visits cluster centers and uses the remaining time for close-range service; local-computing-only (\textbf{LCO}) disables satellite offloading; and full-satellite-offloading (\textbf{FSO}) disables local execution. We also implement a soft actor--critic-based joint trajectory and resource allocation (\textbf{SAC-JTRA}) competitor motivated by recent UAV joint-control designs \cite{zhou2022sactr,qin2025urllc,li2025csac,chen2026lstm_sac}. Its state includes geometry/channel, backlog, and processing information; its action controls trajectory correction and a coarse sensing/offloading split. The agent uses two 128-unit hidden layers, a $2\times10^5$ replay buffer, mini-batches of 256, and 800 episodes. Its learned trajectory is followed by the same resource-refinement stage used for fixed-trajectory comparisons.

To isolate algorithmic effects, every method uses the same GU/satellite geometry, channel realization, endpoints, mission duration, QoS requirement, completion ratio, and hardware limits. After a trajectory is obtained, its continuous resource variables are optimized under the same constraints, so a baseline is not disadvantaged by an arbitrary power or computing assignment. We also report information yield and energy separately; hence, a sensing gain is not interpreted as an overall improvement when it requires disproportionate propulsion or computing expenditure. The experiments were executed in MATLAB R2023a on a 64-bit Windows workstation with a 12th Gen Intel Core i5-12400F CPU and 12 logical processors; reported runtimes are end-to-end wall-clock measurements for each deployment.
\end{reviewfocus}

\subsection{Spatio-Temporal Resource Scheduling and Causality}

\begin{figure}[!t]
\centering
\includegraphics[width=\linewidth]{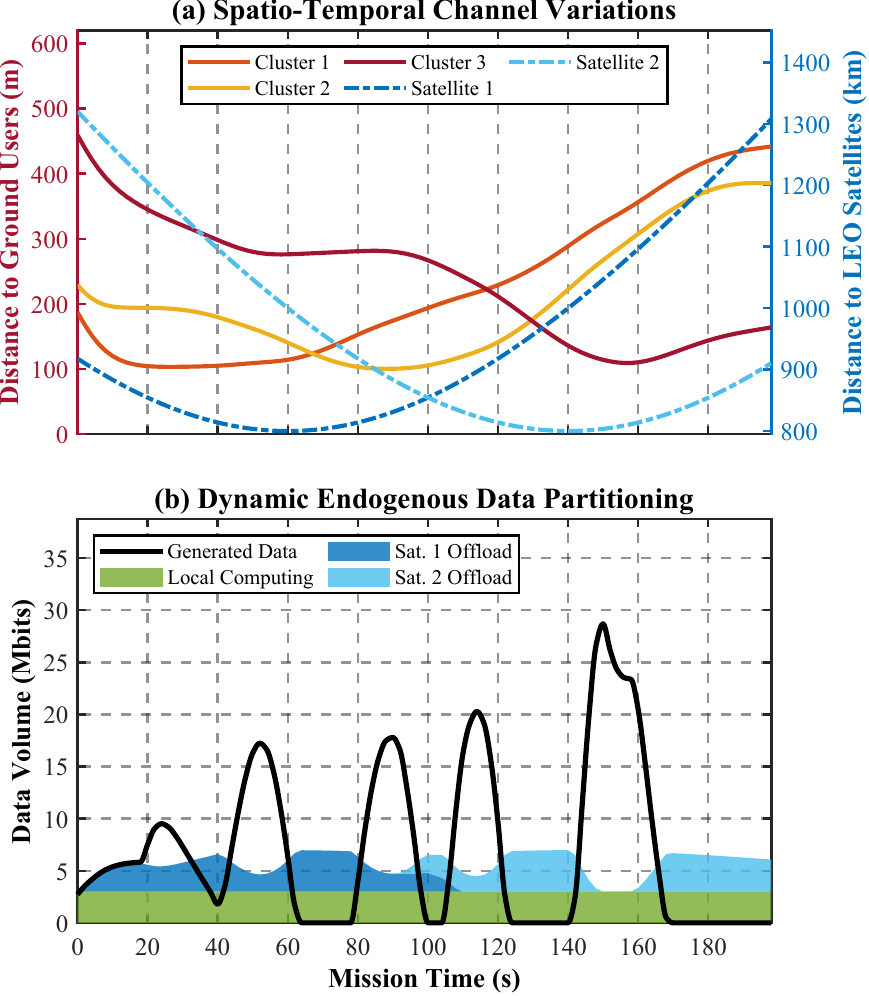}
\caption{(a) Satellite/GU distance variations. (b) Causal partition of endogenous workload (Mbit) between local computing and satellite offloading.}
\label{fig_scheduling}
\end{figure}

\begin{figure}[!t]
\centering
\includegraphics[width=0.96\linewidth]{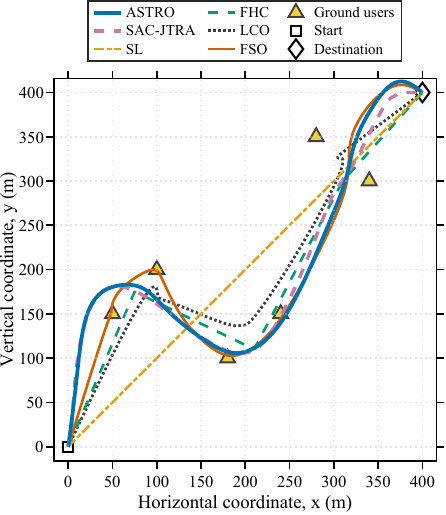}
\caption{2D horizontal trajectory comparison of the UAV under different optimization schemes.}
\label{fig_trajectory}
\end{figure}

\begin{figure}[!t]
\centering
\includegraphics[width=0.96\linewidth]{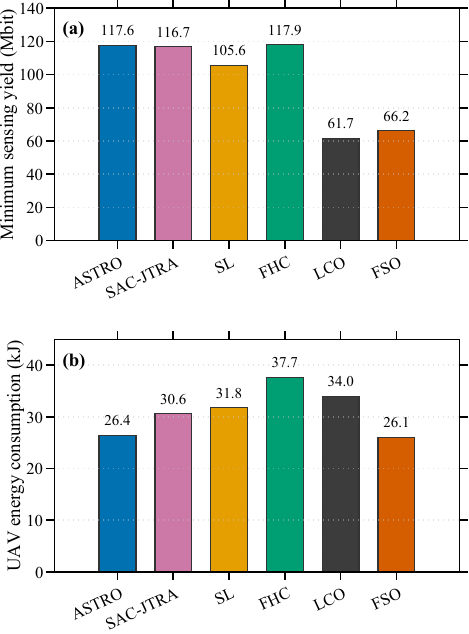}
\caption{System performance comparison: (a) minimum sensing yield and (b) UAV energy consumption.}
\label{fig_performance}
\end{figure}

\begin{figure*}[!t]
\centering
\includegraphics[width=0.94\textwidth]{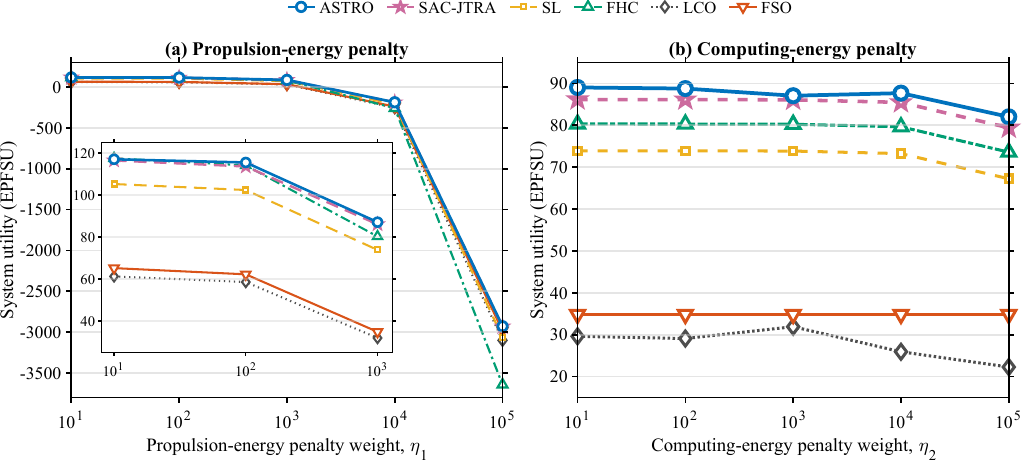}
\caption{System utility (Mbit) versus (a) the propulsion-energy penalty weight $\eta_1$ and (b) the local-computing penalty weight $\eta_2$.}
\label{fig_eta_epfsu}
\end{figure*}

\begin{reviewfocus}
In Fig.~\ref{fig_scheduling}, the black curve is workload-equivalent sensing data, not an ADC bit stream. It peaks near GU clusters, whereas local execution and offloading can lag because \eqref{eq:causality_def} permits queued workload to be served later; this occurs near $t\in[60,80]$ s. Offloading shifts toward the satellite with the better ephemeris-driven link, while the cubic CPU cost and 1.5-GHz limit keep local execution smoother. The figure therefore illustrates sensing--buffer--computing causality rather than instantaneous generation--service equality.

Two features are important. First, delayed processing is feasible only for workload that has already arrived; the causal inequalities never allow future sensing data to be served early. Second, the selected satellite follows the time-varying LEO channel rather than the terrestrial-distance profile. The trajectory therefore shapes when useful data are created, whereas the local/LEO decisions determine how that data can be cleared before mission end. This joint spatial--temporal coordination would be lost under an independent per-slot resource allocation.

\subsection{Trajectory Optimization Behavior}

Fig.~\ref{fig_trajectory} shows the governing tradeoff. SL minimizes distance but remains far from some GUs; FHC improves terrestrial geometry at higher propulsion cost. ASTRO forms a smooth S-curve: sensing fairness and QoS attract it toward clusters, propulsion/acceleration favor smooth motion, and limited downstream service discourages uneconomic workload generation. SAC-JTRA learns similar global curvature but deviates more from target-favorable portions, whereas LCO remains flatter because all admitted workload must traverse the limited onboard CPU.

The S-curve can be read in three regimes without claiming that one constraint is active at every slot. Near the departure-side cluster, max--min sensing and the per-slot communication requirement give target proximity the largest marginal value. Across the central transfer, additional detouring yields less sensing benefit, while propulsion and acceleration penalties favor a smooth connection between clusters. Near the destination-side cluster, the remaining completion horizon and accumulated backlog reduce the value of generating workload that cannot be processed economically before departure. The resulting bends therefore reflect changing marginal bottlenecks---radio geometry, motion energy, and downstream service---rather than a trajectory designed from geometry alone.

\subsection{Performance vs. Cost: System Utility Maximization}

Fig.~\ref{fig_performance} quantifies this tradeoff. SAC-JTRA attains 116.7 Mbit versus ASTRO's 117.6 Mbit, but consumes 30.6 versus 26.4 kJ; ASTRO therefore improves sensing yield by 0.8\% and reduces UAV energy by 13.7\%. FHC obtains the largest raw yield (117.9 Mbit), yet its 0.25\% gain over ASTRO costs 42.8\% more energy. LCO is bottlenecked by onboard processing (61.7 Mbit), while FSO loses the flexibility of local execution.

\subsection{Sensitivity Analysis of Energy Penalty Weights}

In Fig.~\ref{fig_eta_epfsu}(a), increasing $\eta_1$ penalizes propulsion-heavy paths, so FHC deteriorates fastest; ASTRO remains best because propulsion is embedded in its trajectory update. The $\eta_2$ response is milder: FSO is invariant, LCO deteriorates without an alternative tier, and ASTRO/SAC-JTRA can substitute satellite offloading for expensive local execution. We interpret this as resource-substitution flexibility, not as evidence of a monotonic offloading ratio.
\end{reviewfocus}

\subsection{Impact of System Parameters on Energy Efficiency}

\begin{reviewfocus}
We define system energy efficiency (EE) as $\text{EE} = \frac{\min_{k} \sum_{z} \mu R_k^{\text{rad}}[z] \delta_{t}}{E_{\text{fly}} + E_{\text{comp}}}$ (Mbit/kJ), quantifying the system's ability to trade energy for sensing throughput.

In Fig.~\ref{fig:T_EE}, longer missions accumulate energy faster than sensing yield, so EE decreases. ASTRO retains a small advantage over SAC-JTRA; the gap is smallest at $T=100$ s because the tight deadline leaves little trajectory freedom. The single-tier ablations remain well below both joint schemes.
\end{reviewfocus}

\begin{figure}[!t]
\centering
\includegraphics[width=0.96\linewidth]{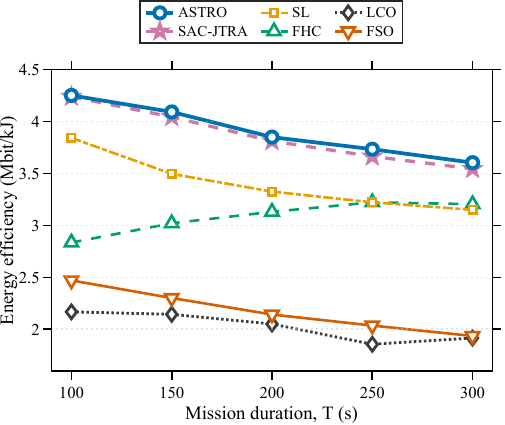}
\caption{System energy efficiency versus the total mission duration $T$.}
\label{fig:T_EE}
\end{figure}

\begin{reviewfocus}
In Fig.~\ref{fig:fmax_EE}, ASTRO and SAC-JTRA improve as extra CPU capacity clears backlog and enables favorable sensing. ASTRO remains slightly better throughout. LCO is most sensitive to the CPU limit, whereas FSO is invariant by construction.
\end{reviewfocus}

\begin{figure}[!t]
\centering
\includegraphics[width=0.96\linewidth]{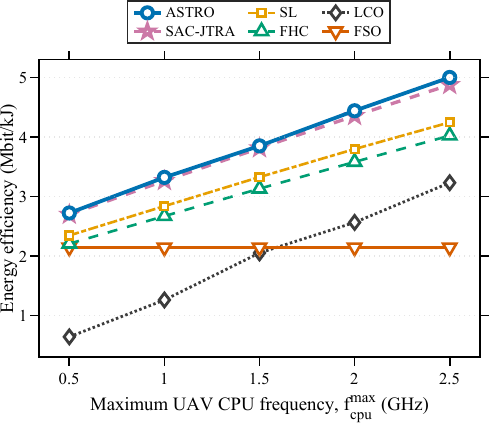}
\caption{System energy efficiency versus the maximum UAV CPU frequency $f_{\text{cpu}}^{\max}$.}
\label{fig:fmax_EE}
\end{figure}

\subsection{Robustness to Random User Deployments and Solution Cost}
\begin{reviewfocus}
The preceding clustered layout is intentionally structured so that the trajectory mechanism can be visualized. To test whether the conclusions depend on that geometry, we additionally generate 30 independent deployments. In each trial, the six GUs are independently and uniformly sampled over $[20,380]\,\text{m}\times[20,380]\,\text{m}$, leaving a 20-m boundary margin, while all other mission parameters are kept unchanged. SAC-JTRA is retrained for every random deployment so that its policy is adapted to the same mission instance rather than reused out of distribution.
\end{reviewfocus}

\begin{figure}[!t]
\centering
\includegraphics[width=0.94\linewidth]{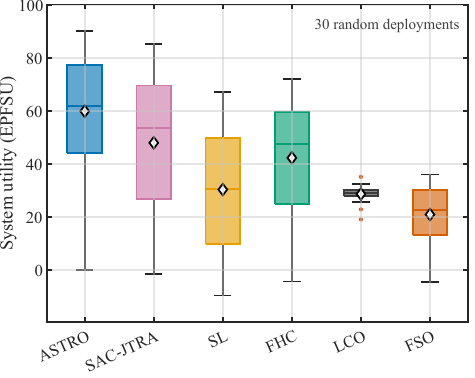}
\caption{EPFSU distribution (Mbit) over 30 independent random GU deployments. Diamonds denote sample means; the center line of each box is the median and the box spans the interquartile range.}
\label{fig:random_topology}
\end{figure}

\begin{reviewfocus}
Fig.~\ref{fig:random_topology} evaluates all six methods on the same 30 random GU deployments, controlling for geometric difficulty. ASTRO achieves the highest mean EPFSU, 59.91 Mbit (standard deviation 21.73 Mbit), versus 48.00 Mbit (23.81 Mbit) for SAC-JTRA, a 24.8\% gain. Their medians are 61.89 and 53.60 Mbit, respectively, a 15.5\% gain. Improvements in both statistics show that the upward distribution shift represents typical deployments rather than a few favorable realizations, while the partial overlap reflects their different difficulty.

ASTRO also lowers mission-specific solution cost: its average time is 331.1 s versus 3018.6 s for SAC-JTRA, an 89.0\% reduction and a $9.1\times$ speedup. These end-to-end measurements cover adaptation to each new topology, including topology-specific training and resource refinement for SAC-JTRA. Together with the interquartile ranges and whiskers, the consistently higher ASTRO mean and median confirm robust utility and substantially lower replanning cost across unseen mission geometries.
\end{reviewfocus}

\section{CONCLUSION}
This paper studied joint trajectory and resource optimization for a UAV-assisted SAG-ISCC architecture in which the sensing action determines the downstream computation arrivals. This decision-dependent arrival process couples UAV geometry and ISAC power to a common buffer served by onboard and LEO computing. EPFSU provides an operator-level sensing--energy scalarization with a Pareto interpretation for positive prices. ASTRO combines alternating optimization with direction-aware inner approximations, a first-order-consistent CPU-energy majorizer, and induced-power lifting; under the stated regularity conditions, every accumulation point is KKT stationary. In the nominal deployment, ASTRO attains 117.6 Mbit with 26.4 kJ, reducing energy by 13.7\% relative to SAC-JTRA at nearly identical sensing yield. Across 30 random deployments, it records 24.8\% higher mean EPFSU and 89.0\% lower mission-specific solution time. Together, these results provide a computation-aware foundation for 6G SAG-ISCC networks, enabling closed-loop orchestration of sensing, communication, mobility, and distributed computing to transform acquired observations into actionable information under mission-time, service, and energy constraints.
\end{revtext}

\ifCLASSOPTIONcaptionsoff
  \newpage
\fi

\FloatBarrier
\bibliographystyle{IEEEtran}
\bibliography{references}

\end{document}